\PassOptionsToPackage{x11names}{xcolor}
\documentclass[manuscript,nonacm]{acmart} %
\AtBeginDocument{%
  }

\makeatletter
\renewcommand{\@authorfont}{\normalfont\normalsize\let\MakeUppercase\@firstofone}
\patchcmd{\@typeset@author@line}{\unskip, }{\par\nobreak\noindent}%
  {}{\PackageError{yatcc}{Could not format the title-page affiliation}{}}
\makeatother

\newcommand{\NAME}{YatCC-AI}

\begin{document}

\title{{\NAME}: LLM Empowered Computer Education Platform and Practice}

\author{Kan Wu}
\author{Haoquan Chen}
\author{Jinkai Zheng}
\author{Yipeng Ouyang}
\author{Qitong Lin}
\author{Zhixin Zhu}
\author{Yuhao Gu}
\authornote{Corresponding authors: Yuhao Gu and Xianwei Zhang.}

\author{Xianwei Zhang}
\authornotemark[1]

\affiliation{%
  \institution{Sun Yat-sen University}
  \city{Guangzhou}
  \country{China}}
\renewcommand{\shortauthors}{Wu et al.}

\begin{abstract}

{
Large-language-model (LLM) assistants are transforming programming, yet students still struggle to cross the chasm between classroom exercises and production-grade systems work: tool-chains evolve faster than textbooks, documentation is fragmented, and local setup remains prohibitive. We present YatCC-AI, an LLM-empowered platform based on in-school HPC clusters that compresses this entire pipeline into a single browser tab.  A containerized IDE (LLVM/Clang, CMake, VS Code) is coupled with  DeepSeek-R1 tutors that provide context-aware chat, code, and experiment guidance, while auto-graded labs scale elastically on HPC resources to return feedback in seconds.  Beyond scaffolding, YatCC-AI embeds LLM-guided optimization experiments—students prompt models to invent passes, autotune heuristics, and analyze speed-ups—thereby expanding their mental model of LLMs from ``pair programmer'' to ``systems co-designer''.  A two-semester study with 265 compiler-course students raised average lab-completion from 83.7 \% to 92.3 \%, and for a representative task from 73.8 \% to 91.7 \%, while reducing learning variance.
}

\end{abstract}

\maketitle
\section{Introduction}

The rapid evolution of artificial intelligence (AI) is driving a profound transformation in software development paradigms. AI-assisted programming tools, including GitHub Copilot~\cite{GitHubCopilot2025}, ChatGPT~\cite{bahrini2023chatgptapplicationsopportunitiesthreats}, DeepSeek-Coder~\cite{deepseek-coder}, have significantly improved coding efficiency and lowered the entry barrier for development. Meanwhile, the complexity of modern development workflows such as CI/CD~\cite{7884954} continues to increase—this not only leads to an increasingly lengthy chain of tool dependencies but also imposes more stringent requirements on the consistency, compatibility, and integration of development environments. This wave of technological transformation has extended to the field of computer education, and universities are facing an urgent need to cultivate new-type technical talents who can adapt to the production processes of the modern industry.

\begin{figure}
    \centering
    \includegraphics[width=.9\linewidth]{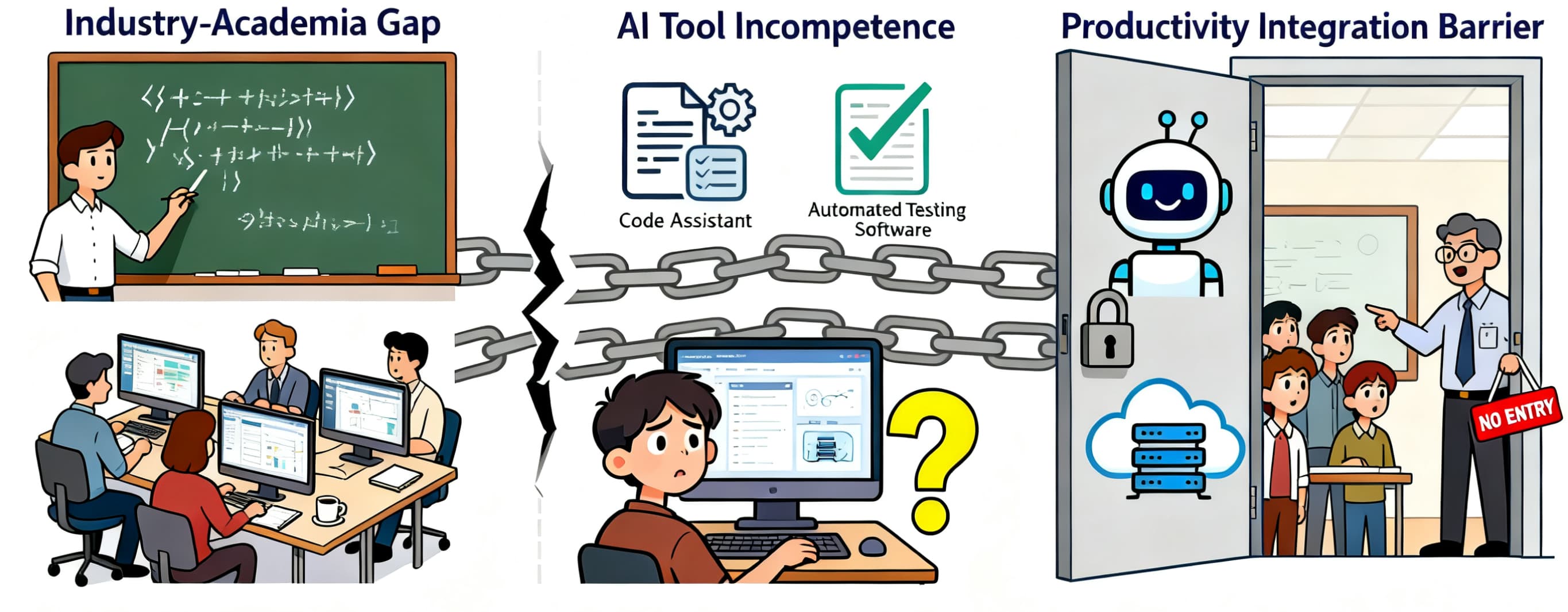}
    \caption{Challenges in modern CS education, which motivate the design of YatCC-AI.}
    \label{fig:gap}
\end{figure}

However, a ``missing class'' exists in computer science education currently, as shown in Figure~\ref{fig:gap}: students generally lack hands-on proficiency in advanced production-grade tools and environments. Most students struggle to independently explore, master, and set up environment configurations that meet modern development standards, which directly hinders the in-depth integration of advanced development paradigms such as AI with the teaching process. Particularly, core computer courses like compilers principles~\cite{ALSU2006}, operating systems~\cite{arpaci-dusseau18:ostep}, and machine learning~\cite{Murphy2012MLPP}, their requirement of software dependencies and hardware resources further exacerbates students' learning barriers. This leads to inconsistent quality in the completion of course experiments and makes it difficult to effectively achieve teaching targets.

To address the aforementioned challenges, this paper designs and develops YatCC-AI—a computer systems course experiment teaching platform empowered by Large Language Models (LLMs) and supported by HPC resources. The YatCC-AI system integrates three core key features: first, a container-based integrated environment that supports multi-role collaboration (for students, instructors, and teaching assistants) and ensures operational convenience; second, an AI intelligent assistant that provides personalized question answering, code debugging suggestions, and experimental idea guidance based on LLMs; third, course content design integrated with LLMs to guide students in exploring cutting-edge technologies.

By building a centralized online cloud development platform, this solution achieves multiple core targets. First, it enables the complete delivery of environments pre-integrated with modern development toolchains, preventing students from wasting unnecessary effort on environment configuration. Second, it demonstrates advanced industrial development workflows to students in a visual and practical manner, stimulating their learning initiative and cultivating relevant skills. Third, it breaks through the computing power bottleneck of personal PCs to meet the demand for high-performance computing resources in systems-related courses. Fourth, it provides teachers with teaching support functions such as experiment management and progress tracking, improving the efficiency of teaching management.

To summarize, this paper makes the following contributions:
\begin{itemize}
    \item Revealing the disconnect between education and practice: We identify the disjunction between university teaching and modern industrial practices, and emphasizes students’ lack of proficiency in using modern development tools such as AI. This issue prevents the effective integration of advanced productivity into classroom teaching.

    \item Proposing an innovative platform-based solution: An online integrated cloud development platform is proposed. By integrating LLM assistants and course experiment frameworks through development containers, the platform provides a ready-to-use integrated environment via online services. The successful implementation of the YatCC-AI platform achieves a zero-configuration, out-of-the-box experience.

    \item The effectiveness and scalability of the platform were verified through a controlled experiment conducted over two semesters involving 265 students. Results show that after using the platform, the completion rate of compiler course experiments increased from 83.7\% to 92.3\%; the scores of low-achieving students significantly improved by 17.4 points; and students' emotional polarity toward the course rose by +0.28.
\end{itemize}

\section{Related Works}
\label{sec:related_work}

{
Research on AI in programming education spans multiple strands. 
LLM-powered assistants promise rapid support but risk over-reliance. 
Online judges scale practice widely, yet often reduce feedback to correctness. 
Work on scaffolding and auto-grading highlights the need for layered hints and scalable infrastructure. 
Together, these lines of work motivate YatCC-AI’s design: pedagogy-aware LLM prompting combined with HPC-backed compiler labs.
}

\paragraph{LLM-powered programming assistants}

{
Large language models and code-generation systems (e.g., Codex, InCoder, AlphaCode) provide the technical backbone for LLM-powered support, establishing benchmarks to reason about correctness, diversity, and hallucination \cite{codex2021,incoder2022,alphacode2022}. However, studies also reveal brittle generalization, insecure idioms, and duplication, prompting retrieval-augmented and cascaded serving strategies such as RAG and FrugalGPT \cite{lewis2020rag,ragsurvey2024,frugalgpt2023}. Beyond technical aspects, educational deployments document how learners adopt distinct patterns (single-prompt, stepwise, hybrid) with varying risks of over-reliance \cite{kazemitabaar2023novices,nguyen2024beginners}, while systems like CodeAid and ChatScratch show that constraints and visual scaffolds can improve conceptual understanding \cite{kazemitabaar2024,chen2024chatscratch}. Empirical work on GitHub Copilot further demonstrates productivity gains but underscores heterogeneous effects that call for pedagogical adaptation \cite{peng2023copilot}. 
Taken together, this literature frames both the opportunities and pitfalls of LLM integration, motivating YatCC-AI to combine pedagogy-aware prompting with immediate, hands-on compiler labs.
}

\paragraph{Online judges and scalable practice platforms}

{
Online-judge (OJ) systems and practice platforms have long provided scalable evaluation of student programs. OverCode, for instance, clustered thousands of solutions to surface representative misconceptions for instructors \cite{glassman2015overcode}. Contest datasets such as CodeForces and CodeContests highlight how difficulty and test coverage shape assessment quality \cite{codecontests2023,alphacode2022}, while widely used platforms such as LeetCode illustrate the popularity of self-paced, large-scale practice environments. However, correctness-only feedback remains a limitation: studies show that novices using LLMs in self-paced practice risk shallow copying unless supported by hints and scaffolds \cite{kazemitabaar2023novices,smolansky2023}. Reviews of automated assessment therefore recommend richer, more formative loops \cite{messer2024survey}. 
Building on these insights, YatCC-AI extends OJ-style labs toward LeetCode-scale practice, pairing incremental exercises with LLM-enhanced feedback and instructor-facing analytics.
}

\paragraph{Scaffolding and formative feedback}

{
Scaffolding and hint generation have been central themes in programming education. Early data-driven approaches such as the Hint Factory generated next-step hints from historical traces \cite{stamper2008hintfactory,rivers2017}, while later work extended this to continuous or edit-distance methods for open-ended tasks \cite{continuoushint2017}. More recently, multi-level LLM-generated hints (orientation $\rightarrow$ instrumental $\rightarrow$ worked example $\rightarrow$ bottom-out) have been explored, with evidence that careful calibration of granularity and provenance improves outcomes and reduces misuse \cite{xiao2024hintfactory,navigating_hint_survey2024,syntax_feedback2023}. However, purely automated scaffolding risks over-dependence, underscoring the value of hybrid designs that integrate LLM reasoning with instructor oversight. 
YatCC-AI adopts such a layered approach, embedding LLM scaffolds within deterministic auto-graders to preserve pedagogical control.
}

\paragraph{Auto-grading and scalable infrastructure}

{
Automated grading infrastructures provide the foundation for scaling CS education. Containerized autograders such as Otter Grader enable secure execution at scale, though challenges of feedback quality and robustness remain \cite{ottergrader_doc,messer2024survey}. Specialized containers and emulators (e.g., RISC-V consoles) further reduce setup costs \cite{nitta2022}, while systems like GreenGrader foreground sustainability by optimizing workload placement \cite{mcswain2023greengrader}. However, integrating LLMs introduces new provisioning and cost pressures: cascaded serving (FrugalGPT) and systems-level optimizations (FlashGen) address latency and cost \cite{frugalgpt2023,flashgen2025,openllmserving2025}, and national HPC platforms are being adapted to educational and LLM workloads \cite{llmxhpc2024,cpe_hpc_eval2024}. 
YatCC-AI builds directly on this work, combining containerized autograding, pedagogical LLM prompts, and elastic HPC-backed execution to deliver scalable, low-latency feedback.
}

\section{Formative Study}

{To better understand the challenges and opportunities system education, we conducted semi-structured interviews with both senior students and junior students who had previously taken or intended to take compiler-related courses. The survey results provide insights into the perceived difficulties, benefits, and expectations regarding compiler experiments, as well as the potential role of Large Language Models (LLMs) as learning assistants. This will provide strong support for the design of Yat-CC.}

\paragraph{Senior Students’ Reflections}
{Both of these senior students who once took the compilation course are in their second year of postgraduate study and had taken this course in their junior year(ages:24; M=3). They generally described it as challenging yet rewarding. They reported that certain experiments, especially those requiring optimization or complex debugging, were difficult to complete within a short time frame. Moreover, the unfamiliar frameworks and tools make the learning curve steep. As one student recalled:
\begin{quote}
    \textit{``The biggest drawback is that the guidance work is not perfect enough. Students often feel confused when they first come into contact with various frameworks and tools''}
\end{quote}
Despite these challenges, senior students acknowledged that the experiments helped them bridge the gap between theory and practice, fostering a system-level understanding of compilers. They agreed that the projects forced them to see how individual algorithms connect within a real compiler framework.
}

\paragraph{Junior Students’ Expectations}
{In contrast, junior students(ages:19-20, M=19.5; F=3, M=3) had little direct experience with compiler courses, but they expressed curiosity and anticipation. Many understood compilation only as the translation of high-level code into machine instructions, without knowing the internal steps. For instance, one student commented:
\begin{quote}
    \textit{``I know compilation is about turning high-level code into assembly or machine code, but I don’t know the principles. I hope to learn the actual steps and logic of how a compiler works.''}
\end{quote}
Their expectations focused on clearer guidance, scaffolded frameworks, and easier entry points. Several students described prior frustrations with system courses where environment configuration consumed more time than learning itself. They emphasized that a well-aligned experiment framework and tutorials would be crucial.
}

\paragraph{Potential use of LLMs}
{A notable finding was the frequent mention of LLMs as study aids. Both senior and junior students reported using tools such as ChatGPT, DeepSeek, or Claude to troubleshoot errors, generate code, and consult official documentation. For example, one participant explained:
\begin{quote}
    \textit{``Sometimes I just let the LLM generate test cases to check my code.''}
\end{quote}
Nevertheless, most students pointed out that simply relying on web-based interfaces of these models limited their effectiveness. In practice, they often had to copy and paste their code piece by piece and constantly switch between different pages, which disrupted their workflow and reduced efficiency. These observations highlight the need for a more integrated solution. Therefore, we argue that designing an AI agent embedded within the Yat-CC platform would allow students to better exploit their potential.
}

\paragraph{From Findings to Design Implications}

{Based on the interviews, we identified several recurring findings that directly informed the design of the Yat-CC platform. These findings not only summarize the challenges reported by students, but also serve as guiding principles for the subsequent course and platform design.}
{
\begin{itemize}
    \item \textbf{Lowering Entry Barriers:} Environment configuration and debugging were reported as major sources of frustration, especially for juniors with limited Linux experience. Yat-CC will provide a pre-configured, cloud-based environment with automated testing and lightweight frameworks to minimize overhead.
    \item \textbf{Unlocking the Potential of LLMs:} Although students frequently relied on web-based LLM tools, they found the constant switching between platforms inefficient. Yat-CC will embed an AI agent within the platform to offer in-place code generation, debugging support, and personalized guidance, thereby enabling students to fully leverage LLMs.
\end{itemize}
}

{In summary, the survey findings highlighted both the value and the limitations of existing compiler education practices. By mapping these findings into concrete design choices, we ensure that Yat-CC directly responds to student needs and serves as a bridge between Contemporary Computer Education and the emerging demands of the AI era. This motivates the design strategies presented in the following section.}

\section{Design of YatCC-AI}

\subsection{Overview}

\begin{figure}[!h]
    \centering
    \includegraphics[width=.9\linewidth]{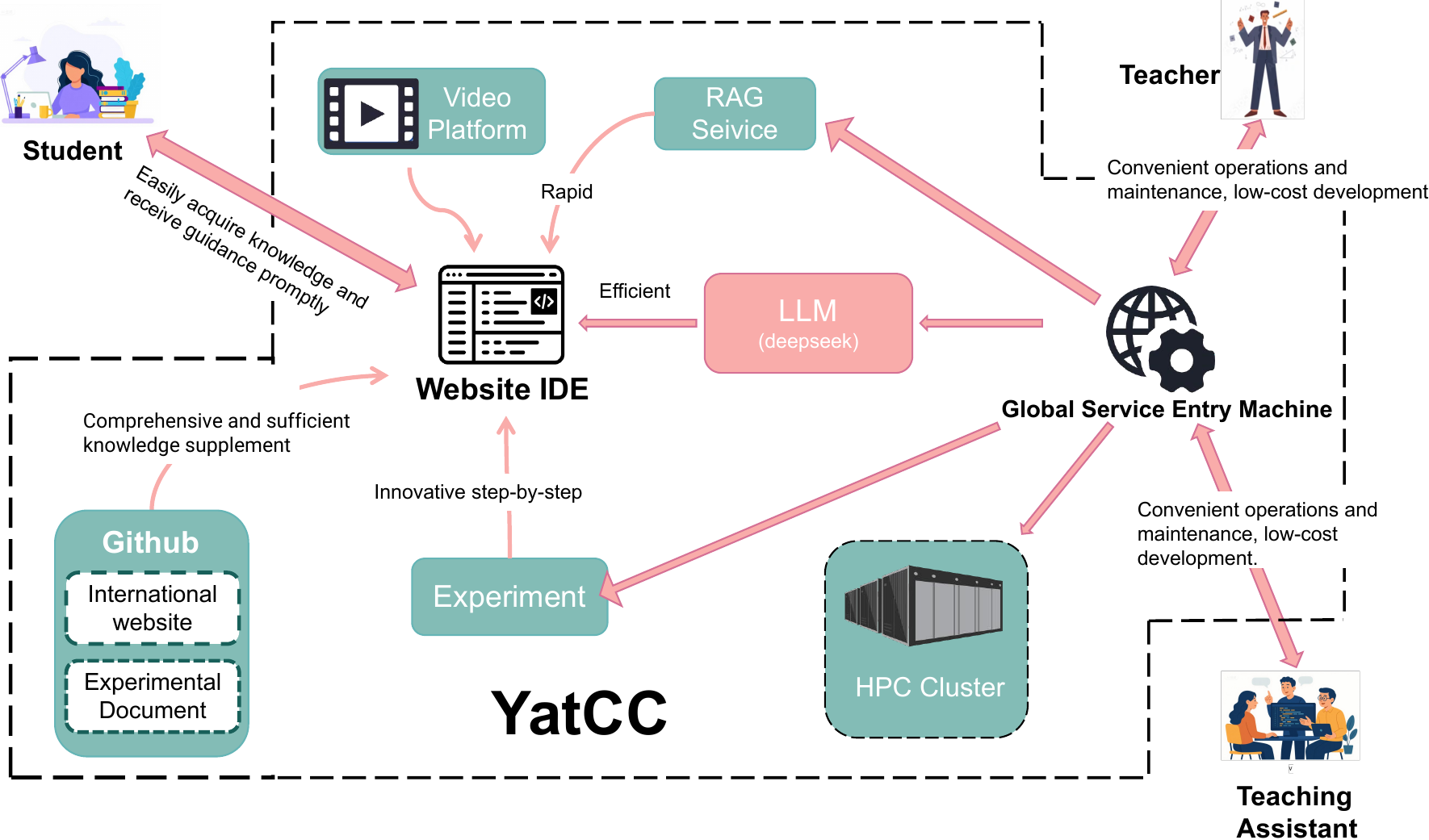}
    \caption{Overview of the YatCC-AI platform. Based on in-school HPC clusters, the platform provides a unified solution for system course experiments, enabling convenient and effective experiences for instructors, teaching assistants, and students.}
    \label{fig:overview}
\end{figure}

To achieve the outlined design goals, we developed YatCC-AI (as illustrated in Figure 2),
{an online development platform} that streamlines the workflow for students, instructors and their assistants through seamless human-computer interaction.
Students can develop online in the Web IDE, which is guided by {a large-language-model (LLM) teaching assistant enhanced with Retrieval-Augmented Generation (RAG) capabilities}.
{Together with the collaboration of the project templates, tutorial documentation and videos from the courses, the platform establishes a comprehensive experimental teaching solution.
}

{The core experience of students is a container-based Linux integrated environment dedicated to the course experiment. The integration of development tools and project templates enables an out-of-the-box usage, eliminating all entry barriers and allowing students to code right away.
}
The LLM teaching assistant offers real-time, context-aware support, answering questions and providing code suggestions, {flattening the learning curve}.
{With the support of an automatic assessment service, students can iteratively check their work progress, establishing positive feedback in their learning process as soon as possible.
}

\begin{figure}[!h]
    \centering
    \includegraphics[width=.8\linewidth]{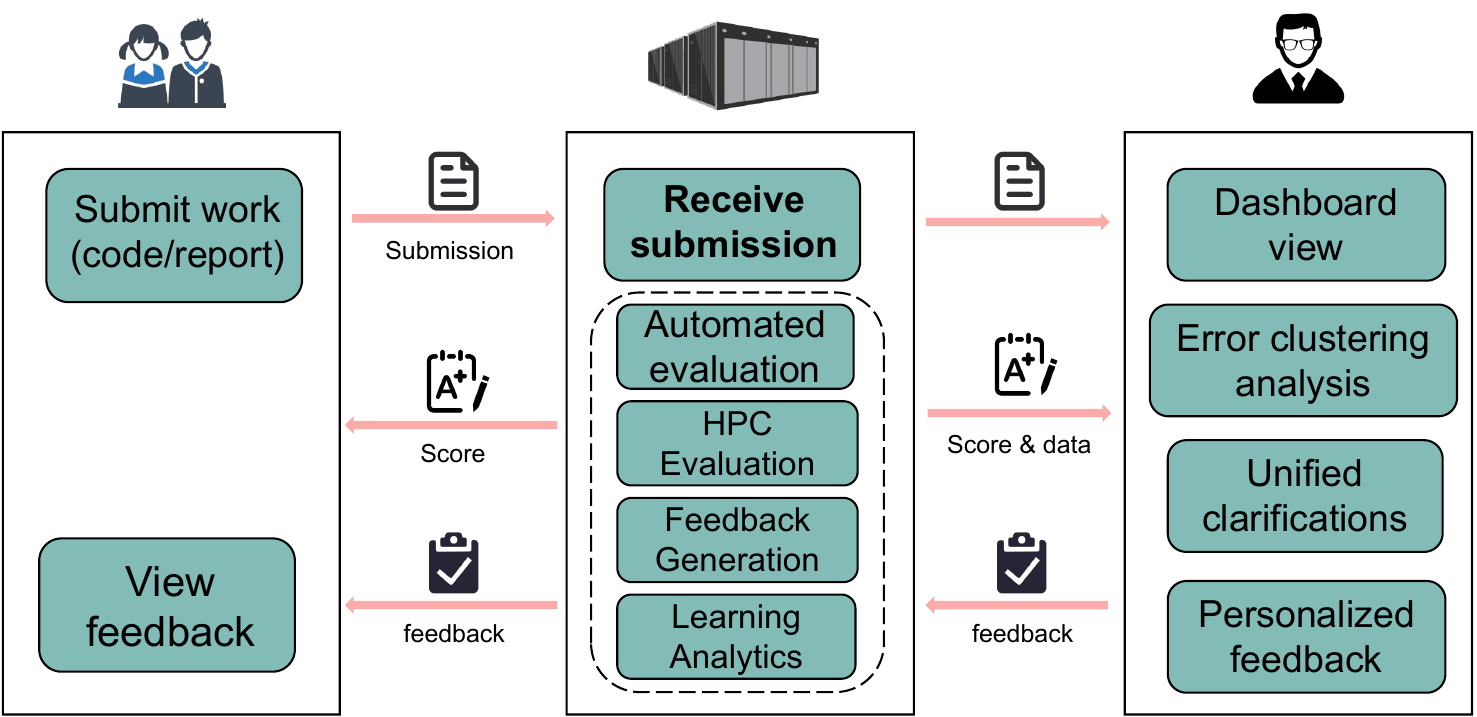}
    \caption{Automated evaluation and feedback pipeline with instructor-TA interaction. Students submit code or reports for automated evaluation. The system generates personalized feedback and unified clarifications, delivered directly to students. Instructors and TAs monitor results and analyze learning patterns through an interactive dashboard, enabling timely interventions and personalized guidance.}
    \label{fig:pipeline3}
\end{figure}

{The unified environments provided by the platform not only avoid unnecessary problems caused by differences in students' PCs, but also allow the unified management from the teaching team, for example, updating homework after release, as shown in Figure~\ref{fig:pipeline3}. The platform's online nature centers all student data, including their working space, enabling time-space unconstrained remote access for the teaching assistants: the assistants can fix bugs in students' code whenever they want, without the need to bring the students' PCs to them. This greatly reduces the support overhead for the teaching team. The statistical data on student behavior collected from the platform can further help the teaching team upgrade and improve their course content.
}

{By integrating all these features, YatCC-AI has greatly improved students' learning experience, significantly reduced teaching costs, and enabled the promotion of high-quality course content to a wider audience.
}

\subsection{The Integrated Environment}

We emphasize that an integrated environment encompasses more than the student-facing IDE: the underlying software stack, system configuration, and directory layout are equally decisive for the learning experience. To provide a clean, dedicated OS instance we developed a container based on Linux namespaces that delivers an isolated user space on a shared kernel. Prioritizing usability and compatibility, we selected Ubuntu as the base image and installed the YatCC controller together with a course-specific software stack to form the delivered environment.

The embedded YatCC controller runs as the container init process: it monitors runtime state, communicates with a central control core to execute management commands, and supports remote maintenance (for example, pushing instructor updates). The controller also mediates asynchronous operations (e.g., assignment submission and data transfer) and records students’ operational histories—build events, test runs, and LLM invocation logs—providing instrumentation for pedagogical assessment and system tuning.

The base image includes a VSCode-based web IDE that provides a “zero-install, ready-to-use” experience, along with YatCC-integrated plugins (an LLM chat panel, intelligent code completion, and an automated grading panel; see Fig. 4). Courses may extend the image with additional toolchains (GCC/Clang), build systems (Make/CMake), debuggers (GDB), and third-party libraries as required. SSH access and Jupyter interfaces are available as fallback debugging channels.

A central design choice is the separation of system state from user data: student workspaces are mounted on external storage at /io, while the remainder of the container filesystem is ephemeral. On restart, all data except /io reverts to the image state. This approach prevents crash-induced downtime, enables instructors to update the system without risky in-place upgrades, and simplifies migration across HPC nodes—thereby improving startup times and overall cluster utilization.

Collectively, these design decisions produce a scalable, efficient, and robust development environment that mitigates hardware heterogeneity across students’ machines, exposes learners to industry-grade workflows, and provides a stable integration point for AI assistants.

\begin{figure}[htbp]  %
    \centering  %
    \includegraphics[width=0.8\textwidth]{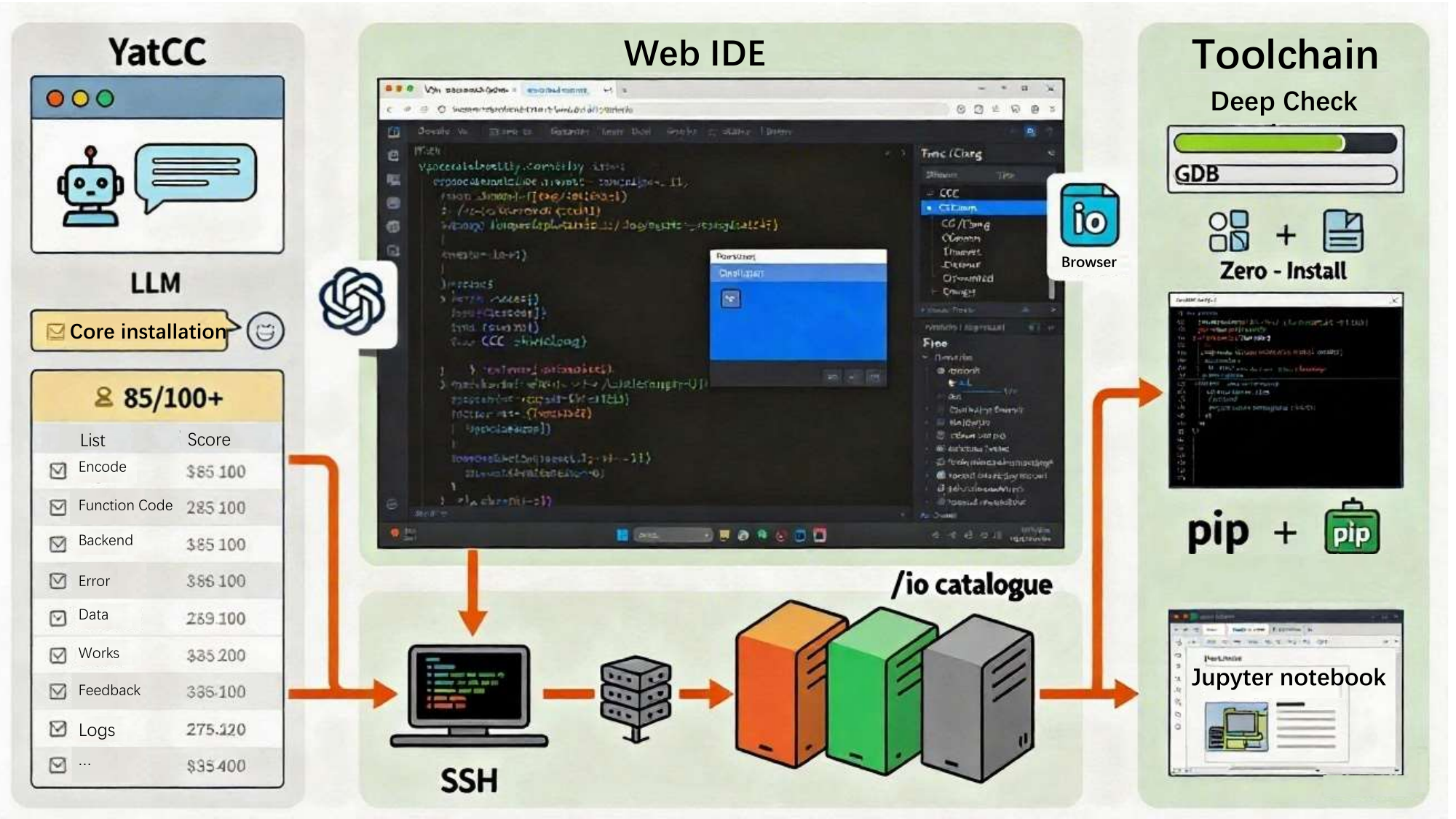}  %
    \caption{User Interface Overview of the Programming Assistance System. The interface integrates three core functional areas: an LLM interaction panel for conceptual clarification, code generation, and debugging support; a coding section for program development; and an automated grading terminal that provides real-time feedback on code submissions.}  %
    \label{fig:example}  %
\end{figure}

\subsection{The LLM Assistant}
\begin{figure}[!h]
    \centering
    \includegraphics[width=.9\linewidth]{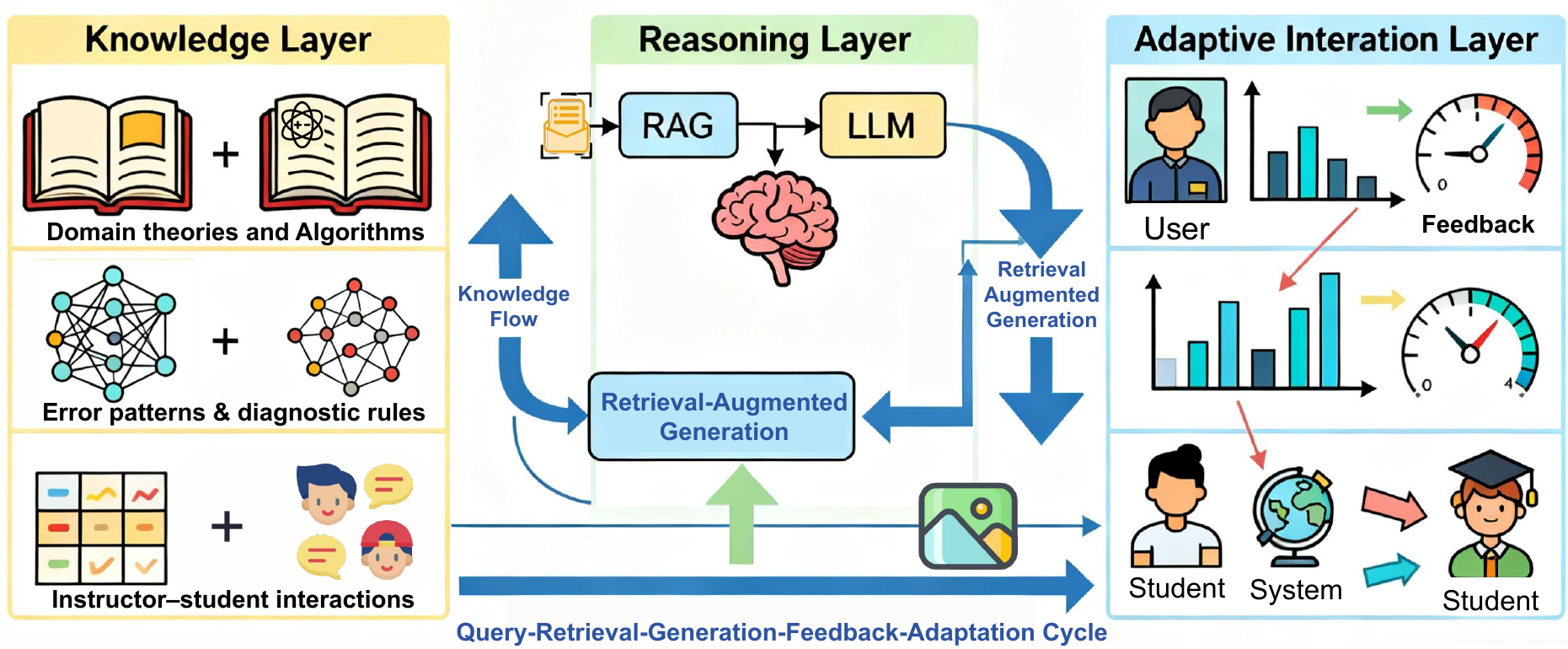}
    \caption{Three-layer of YatCC-AI LLM assistant: Knowledge, Reasoning, and Adaptive Interaction, from which students get learning cycles.}
    \label{fig:LLM_layer}
\end{figure}

The YatCC-AI LLM assistant adopts a three-layer architecture—Knowledge, Reasoning, and Adaptive Interaction—to provide personalized support in compiler education, as shown in Figure 5. This design reflects a key HCI motivation: creating intelligent systems that are technically reliable while adapting to learners’ needs. By combining structured knowledge with generative reasoning and adaptive feedback, YatCC-AI establishes a closed-loop workflow of query, retrieval, generation, feedback, and adaptation.

The knowledge layer serves as YatCC-AI’s foundation, addressing a central challenge in LLM-based education: grounding generative outputs in reliable, domain-specific resources. It achieves this by integrating diverse educational materials into a unified knowledge graph, which enables efficient retrieval, recombination, and contextualization. The sources of knowledge include (1) domain theories and algorithms that establish conceptual foundations, (2) curated error patterns and diagnostic rules that capture typical misconceptions and corrective strategies, and (3) de-identified instructor–student interactions and FAQs that reflect authentic pedagogical dynamics. By fusing these heterogeneous resources with efficient indexing, the layer ensures responses remain accurate, traceable, and reusable, thereby enhancing reliability, transparency, and pedagogical value while mitigating hallucinations in educational deployments of LLMs.

The reasoning layer functions as YatCC-AI’s cognitive engine, interpreting learner queries and producing contextually relevant responses. It employs a retrieval-augmented generation (RAG) pipeline that retrieves aligned knowledge from the knowledge layer and provides it as structured input to the LLM. This hybrid design combines generative fluency with domain grounding, reducing overgeneralization and enhancing reliability. Beyond answering questions, it delivers explanatory feedback, diagnoses misconceptions, and scaffolds problem-solving. By linking static expertise with dynamic learner interaction, the reasoning layer exemplifies HCI principles of coupling computational intelligence with human-centered responsiveness.

The adaptive interaction layer personalizes learning by modeling learner behaviors such as error recurrence, help-seeking frequency, persistence, and mastery progression. Using this profile, the system dynamically adjusts the granularity, tone, and strategy of feedback. Novices receive step-by-step explanations and procedural guidance to lower entry barriers, while advanced learners get hints, heuristic prompts, or partial solutions that foster independent reasoning and knowledge transfer. This adaptability transforms interaction from static question–answer exchanges into an evolving tutoring relationship calibrated to cognitive development. From an HCI perspective, it illustrates how interactive systems can remain responsive to learner state, context, and goals, thereby supporting personalized and sustainable growth.

Together, these three layers form a framework that integrates structured knowledge, semantic reasoning, and adaptive interaction. In compiler education, YatCC-AI helps learners identify problems, grasp abstract concepts, and refine solutions. More broadly, the architecture shows potential for transfer to other domains where grounding, reasoning, and personalization are essential. By uniting knowledge representation, generative AI, and user modeling, YatCC-AI exemplifies a reliable yet adaptable design paradigm. For HCI researchers, it offers a replicable pathway toward intelligent educational systems that deliver accurate information while aligning with learners’ evolving cognitive and behavioral profiles.

\subsection{The LLM-Fused Course Design}

The integration of LLMs into this platform is further reflected in its deep integration with the curriculum content system—specifically, by designing LLM-based experiments to guide students in exploring the interdisciplinary applications of AI in professional fields.

Taking the "Compiler Principles" course as an example, the platform leverages the aforementioned technical system to design an end-to-end LLM-based compiler optimization experiment. The experimental task requires students to develop a lightweight compiler optimizer. Unlike traditional approaches that rely on static analysis rules (e.g., loop unrolling and constant propagation), the optimization logic of this optimizer generates optimized code by invoking LLMs. The goal of this experiment is to guide students in comparing the differences between traditional heuristic optimization methods and AI-driven optimization methods. This task directly aligns with current research hotspots in the compiler field, such as LLM-based code generation for compiler optimization, thereby enhancing the cutting-edge nature of the experimental content.

In terms of specific implementation, students need to embed LLM invocation logic into the optimizer code: compiler intermediate code (e.g., LLVM IR) is input as a prompt, and an inference request is sent to the platform's LLM service via the underlying middleware. The generated optimized code is then retrieved and integrated into the compilation process. When the optimizer completes compilation and runs, LLM invocations are triggered in real time. After students submit their assignments, the evaluation system executes the code using the same LLM service instance and invocation parameters—this ensures the consistency of evaluation results and avoids biases caused by differences between LLM instances or parameters.

To improve development efficiency, the platform also provides an interactive programming interface for Python and Bash. Within this interface, students can input sample intermediate code, adjust prompt templates, and quickly test the effectiveness of LLM prompt design. They can also view the generated optimization results in real time, eliminating the need to repeatedly compile and run the entire optimizer program. This significantly reduces debugging costs.

\section{Evaluation}

\subsection{Experiments Setup}

{We report a two-year, mixed-methods field assessment of YatCC-AI embedded in the required Compiler Construction course at a large public university.  The study spanned four consecutive semesters (Spring 2024–Spring 2025), yielding complete data from 265 second- and third-year undergraduates (Year-1 cohort n = 100; Year-2 cohort n = 165), two core instructors (ages 30–35), and ten senior TAs.  
Participation was mandatory for course credit but all performance metrics were de-identified for analysis. The protocol was anchored on three CHI-relevant research questions:}
\begin{figure}
    \centering
    \includegraphics[width=1\linewidth]{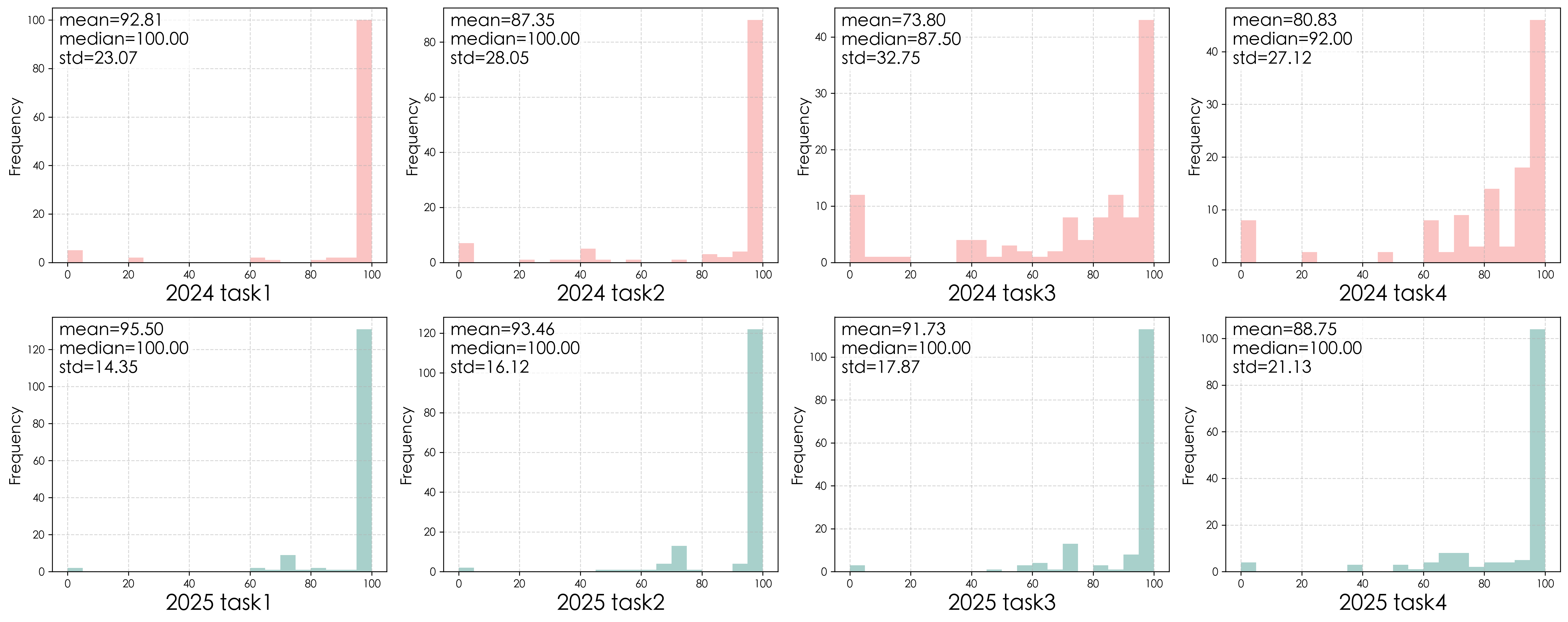}
    \caption{Grade Distributions, 2024 vs. 2025, Scores Become More Concentrated and Shift Toward the High End in 2025}
    \label{fig:placeholder1}
\end{figure}
\begin{enumerate}
    \item \textbf{Learning effectiveness}: Does YatCC-AI differentially improve outcomes for low-prior-achievement students?
    \item \textbf{Affective barriers}: Does the platform reduce perceived entry threshold and emotional load? 
    \item \textbf{Instructional agility}: Does it enhance instructor feedback speed and pedagogical flexibility?
\end{enumerate}

A quasi-experimental, cohort-controlled design was employed.  Both years completed the same four sequenced labs of monotonically increasing complexity.  Lab artefacts were automatically graded (unit + integration tests, 0–100) and students submitted a 300-word project report after each milestone.  We mined these reports with TextBlob sentiment analysis (polarity $\in$ [0,1]) and LDA topic modelling to track frustration, confidence, and conceptual focus over time.

To quantify equity, we administered a secure, cohort-specific 100-point final exam. Exam variance was used as a distributional proxy: lower variance implies weaker students converging toward stronger peers.

\subsection{Learning effectiveness Improvement}
{To examine whether YatCC-AI differentially benefits students with lower prior achievement, we compared the distribution of task scores across two consecutive cohorts (2024 vs. 2025). Figure \ref{fig:placeholder1} presents the histograms of scores for each task, alongside descriptive statistics (mean, median, and standard deviation).}

{The 2025 cohort outperformed the 2024 cohort across all four tasks, with higher means, reduced variance, and greater inclusivity of outcomes. In Task 1, the mean rose from 92.81 (2024) to 95.50 (2025), while the standard deviation declined from 23.07 to 14.35. These improvements intensified in later tasks: Task 3 showed the largest gain, with the mean increasing from 73.80 to 91.73, the standard deviation dropping from 32.75 to 17.87, and the median rising from 87.5 to 100. Task 4 similarly improved, with the mean climbing from 80.83 to 88.75, the standard deviation reduced from 27.12 to 21.13, and the median increasing from 92 to 100. Importantly, whereas the 2024 distributions were more dispersed—with several students struggling on advanced tasks—the 2025 cohort exhibited fewer extreme low scores and tighter clustering near the maximum. Taken together, these results highlight not only overall performance gains but also a “compression effect,” whereby students with weaker preparation performed more consistently alongside their peers, as reflected in median scores at or near 100 across all tasks.}

{We attribute these improvements to two core design principles of YatCC-AI. First, the course framework emphasizes plug-and-play accessibility through pre-configured environments and automated workflows, lowering the entry barrier for students—particularly those without prior Linux or large-scale project experience—and easing the steep learning curve of compiler courses. Second, the integrated AI agent delivers adaptive scaffolding, including debugging support, explanatory feedback, and strategic guidance, which becomes especially valuable for complex tasks. This adaptive assistance enables students to refine their approaches while reducing frustration and disengagement.}

{To sum up, these results indicate that YatCC-AI has a disproportionately positive impact on students with previously lower grades. By pre-configuring the environment and automating the workflow to lower the threshold for getting started with experiments, and embedding an artificial intelligence support system, the course environment helps narrow the gap in grades while enhancing overall learning efficiency.}

\subsection{From Frustration to Engagement}
\begin{figure}
    \centering
    \includegraphics[width=.95\linewidth]{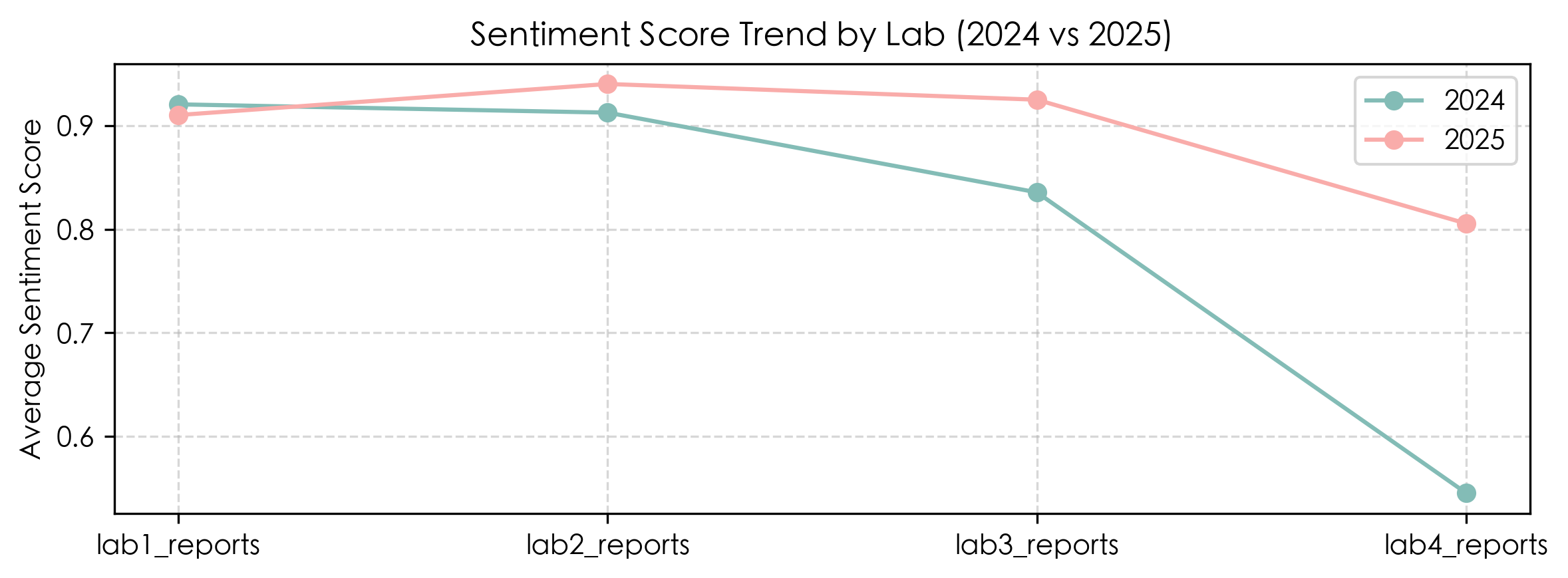}
    \caption{Sentiment score trends by lab (2024 vs. 2025). Higher values indicate more positive student reports.}
    \label{fig:sentiment_trend}
\end{figure}

{Tracking students' emotional trajectories helps reveal learning barriers. The four Compiler Construction labs are scaffolded from the introductory “lexer” lab to the most demanding lab “backend”, requiring students to integrate complex theories, navigate evolving tool-chains, and debug multi-layer errors. These hurdles can accumulate and create a “barrier effect”, in which students struggle to make progress and experience a decline in motivation. Historically, students have reported higher levels of frustration in the later labs, which in turn slows down their learning and reduces overall engagement.}

 {Figure~\ref{fig:sentiment_trend} shows the average sentiment scores reported by students across all four labs, comparing the 2024 semester (without YatCC-AI) and the 2025 semester (with YatCC-AI). Scores in 2024 fell steadily from 0.92 in lab 1 to 0.55 in lab 4, consistent with reports of frustration in later labs. In 2025, scores were higher in three of four labs, with lab 4 improving by 47.2\%. This suggests that while students still recognized the inherent difficulty of the material, they felt better supported and were able to maintain a more positive mindset even in the face of challenging tasks.}

{We attribute these gains to two factors. Firstly, YatCC-AI’s RAG-powered agent delivers context-relevant help on demand, reducing time spent searching documentation and resolving blockers. Secondly its plug-and-play environment removes setup friction, letting students focus on core learning tasks. Together, these features reduce both technical and emotional barriers, yielding smoother progress and greater resilience.}

\subsection{Enhancing Guidance and Pedagogical Flexibility}
{Another equally important aspect of YatCC-AI lies in its impact on teaching agility - specifically, it can simplify daily support, accelerate feedback, and enable teachers to flexibly meet students' needs. In the 2024 cohort, students often reported struggling in the absence of sufficient guidance. For example, one student reflected, “\textit{It was too difficult to debug… I spent a lot of time heading in the wrong direction before I learned to visualize the parsing process}” (Student, 2024). Such accounts illustrate how limited and delayed assistance could leave learners uncertain about how to proceed, especially in the face of complex compiler tasks.}

{By contrast, students in 2025 consistently highlighted the effectiveness of the YatCC-AI platform in providing structured guidance and continuous feedback. Rather than waiting for TAs’ availability, they could rely on the integrated AI agent to act as an intelligent assistant. As one student described, the process of iteratively comparing outputs with reference answers and gradually raising their scores was “\textit{demanding but deeply rewarding,}” underscoring how immediate feedback transformed difficulty into motivation (Student, 2025). Another noted that "\textit{confronting the complexity of compiler development, I progressed from initial confusion to eventual success, and in the process gained not only technical competence but also a stronger sense of confidence.}" (Student, 2025). This perception of improved mastery is further supported by theoretical exam results, where the variance in scores decreased from 169.89 in 2024 to 146.28 in 2025, indicating more consistent understanding across the cohort.}

{Importantly, the system also expanded instructors’ pedagogical flexibility. In 2024, teaching assistants frequently found themselves consumed by fragmented troubleshooting requests. As one TA reflected, “\textit{Most of my office hours were spent helping students fix setup issues—missing dependencies, broken Makefiles, mismatched compiler flags—problems whose answers were often already buried somewhere in the documentation}” (TA, 2024). Faculty echoed this frustration: “\textit{Progress was constantly interrupted; each week we had to slow down for students who were still stuck on environment issues rather than the compiler concepts themselves}” (Instructor, 2024).  }

{By 2025, with YatCC-AI in place, TA workload shifted dramatically. One TA explained, “\textit{The LLM assistant took care of the repetitive questions, letting us focus on deeper conceptual clarifications and more creative debugging help}” (TA, 2025). Faculty similarly observed, “\textit{Students were consistently ready for lab sessions and finished exercises more confidently, which allowed us to introduce more advanced and cutting-edge topics without leaving anyone behind}” (Instructor, 2025). These perspectives reinforce that YatCC-AI not only lightened instructional overhead but also empowered instructors to raise the ceiling of what could be taught within a single semester.}

{Overall, the evidence indicates that YatCC-AI substantially enhances instructional agility. By bridging the guidance gap that previously constrained low-achieving students and by automating routine support through scalable feedback, the system not only accelerated assistance but also enabled instructors to adapt their teaching more flexibly and effectively.}

\subsection{Service Cost and Sustainability}

Finally, we evaluated a critical question: the service cost of the YatCC-AI platform. Obviously, having students use a centralized on-campus cluster instead of scattered PCs incurs costs, which directly affect the sustainability of the solution. To address this, we collected key usage data of the platform, as shown in Table \ref{tab:statistics}.

\begin{table}[h]
    \caption{YatCC-AI Platform Statistics}
    \centering
    \setlength{\tabcolsep}{3pt}
    \begin{tabular}{c|c|c|c|c|c}
    \toprule
    \textbf{Service Metric}
        & Online Time
        & Request Number
        & Workspace Start
        & Workspace Usage
        & LLM Tokens
        \\
    \hline
    \textbf{Value}
        & 6073.63 hours
        & 1138035
        & 6868 times
        & 17901.23 hours
        & 348667400
        \\
        \bottomrule
    \end{tabular}
    \label{tab:statistics}
\end{table}

Table \ref{tab:statistics} presents the statistical results of serving 150 students over one semester (6 months). On average, each student requires approximately 120 hours of workspace time (depending on course content) and 2400k LLM tokens. Calculated based on our on-campus cluster pricing and the market pricing of LLM inference services, the costs for these two components are approximately 4\$ and 2.8\$ respectively, which constitute the variable part of the total cost. In addition, the 6-month cost of the YatCC-AI central control service itself (including dedicated servers, domain names, etc.) is approximately 280\$. From this, the cost formula of one semester can be derived (where N represents the number of students): $Fee \approx 280\$ + N \cdot 6.8\$$ . For a class of 100 students, the total cost is only about 960\$. We believe this cost is fully affordable, and thus the service is sustainable.

\section{Discussion and Future Work}

While YatCC-AI successfully foregrounds sustained, task-oriented dialogue with large language models, our classroom observations revealed a subtle but consequential side-effect: LLM hallucinations can be mis-attributed by students as personal incompetence. When the model emits an apparently authoritative yet erroneous explanation—e.g., an invented optimization pass flag or an incorrect ABI rule—learners frequently conclude that they have misunderstood the concept rather than questioning the tool. This misattribution was rare in earlier, domain-general LLM experiments because tasks were intentionally simple and errors were self-evident. In the high-complexity, low-tolerance environment of compiler construction, however, the same hallucinations masquerade as nuanced domain truths, making them harder to detect and more corrosive to learner self-efficacy. Future efforts will therefore shift from “smarter answers” to “safer co-thinking,” organized around three themes:

\begin{itemize}
\item \textbf{Trust calibration.}  
We will layer lightweight provenance cues, uncertainty markers, and external sanity checks into the conversation so that students develop an intuitive sense of when to accept, challenge, or cross-examine the tutor’s guidance.

\item \textbf{Adaptive pedagogy.}  
By converting fine-grained interaction traces into dynamic learner portraits, the system will modulate explanation depth, hint frequency, and task complexity on the fly, while preserving instructor visibility and override rights.

\item \textbf{Generalizability and longevity.}  
Federated deployments across diverse institutions, coupled with longitudinal follow-ups, will reveal whether short-term learning gains endure, transfer to internships or open-source work, and remain practical under real-world budget and privacy constraints.
\end{itemize}

Together, these directions aim to transform YatCC-AI from a conversational convenience into a resilient pedagogical partner that sharpens—not blunts—students’ critical judgment.

\section{Summary}

We identify a growing chasm between the capabilities of modern LLM programming assistants and the reality of university computer-systems courses: students still begin with multi-day ``environment boot camps'', while instructors drown in mechanical debugging.  Using compiler construction—an exemplar whose steep toolchain and opaque feedback loops deter even motivated learners—we designed YatCC-AI, a browser-based platform that fuses (i) a zero-install IDE pre-loaded with LLVM/Clang, CMake, and VS Code, (ii) DeepSeek-R1 models fine-tuned for Socratic dialogue, code generation, and optimization exploration, and (iii) auto-graded labs that scale on HPC clusters to deliver pass-level feedback in seconds.
{Across two semesters and 265 students, YatCC-AI raised average lab-completion rates from 83.7\% to 92.3\%, and for a representative capstone task from 73.8\% to 91.7\%. Sentiment analysis showed that students reported more positive affect in three out of four labs, with the most difficult lab’s sentiment score improving by 47.2\% compared to the previous year. These results indicate that YatCC-AI not only increases task completion but also helps students maintain a more positive mindset when facing complex challenges.}  Students moved from “intimidated by LLVM” to “motivated to contribute upstream,” while TAs shifted from “debuggers” to “learning designers.”  Beyond compilers, our open-source blueprint shows how LLM-HPC synergy can democratize and deepen all systems education—making advanced computer-systems mastery humane, scalable, and inspiring.

\bibliographystyle{ACM-Reference-Format}
\bibliography{ref}

\end{document}